\documentclass[12pt]{iopjournal}

\usepackage{amsmath,amssymb,bm}
\usepackage[percent]{overpic}
\usepackage{sansmath}
\usepackage{placeins}
\hypersetup{
  pdftitle={Nonlinear cyclotron-resonant dynamics of a global Alfvén eigenmode
            driven by full-orbit energetic particles in DIII-D plasmas},
  pdfauthor={Hanzheng Li, Yasushi Todo, Hao Wang, Zhe Chen},
  pdfsubject={Nuclear Fusion manuscript},
  pdfkeywords={full orbit, energetic particles, global Alfvén eigenmode,
               kinetic–MHD hybrid simulation, cyclotron resonance},
  pdflang={en},
}

\newcommand{\etal}{\emph{et al}}       % IOP style: no full stop
\newcommand{\doi}[1]{\href{https://doi.org/#1}{doi: #1}}

\begin{document}

\articletype{Paper}

\title{Nonlinear cyclotron-resonant dynamics of a global Alfv\'en eigenmode
driven by full-orbit energetic particles in DIII-D plasmas}

\author{Hanzheng Li\footnote{Author to whom any correspondence should be
addressed.}, Yasushi Todo, Hao Wang and Zhe Chen}

\affil{National Institute for Fusion Science, 322-6 Oroshi-cho,
Toki, Gifu 509-5292, Japan}

\email{li.hanzheng@nifs.ac.jp}


\begin{abstract}
A full-orbit energetic-particle $\delta f$ module is developed in the
kinetic--magnetohydrodynamic (MHD) hybrid code MEGA to investigate the
nonlinear evolution of a counter-propagating global Alfv\'en eigenmode in a
low-field DIII-D plasma.
The $n=-16$ mode is the most unstable sampled mode in the linear toroidal mode
number scan, as in earlier simulations with the hybrid code HYM.
The frequency of this mode in MEGA, $0.595$ times the on-axis deuteron
cyclotron frequency, is close to the plasma-frame experimental estimate.
In the resonant-particle analysis, the mode is found to interact mostly with
co-passing particles through the Doppler-shifted cyclotron resonance.
In the nonlinear phase, particle energy, magnetic moment and toroidal
canonical momentum vary along paths consistent with two approximate
wave--particle invariants.
After saturation, the pitch-angle distribution is flattened within a selected
phase-space window, where the value at the initial peak decreases by about
$45\%$.
For all energetic particles, the canonical-momentum distribution changes much
less than the pitch-angle distribution.
This is consistent with redistribution primarily in velocity space and weak
radial transport during the simulation.
\end{abstract}

\section{Introduction}
\label{sec:intro}

Energetic particles produced by neutral-beam injection, ion-cyclotron heating
and fusion reactions can destabilize Alfv\'en waves through resonant
interactions \cite{Heidbrink2008,ChenZonca2016,BreizmanSharapov2011,Gorelenkov2014,Salewski2025}.
Low-frequency toroidicity-induced Alfv\'en eigenmodes (TAEs)
\cite{ChengChenChance1985} and energetic-particle modes (EPMs)
\cite{McGuire1983,ChenWhiteRosenbluth1984,Chen1994EPM} have been investigated
extensively, and these modes are commonly modeled with a drift-kinetic
guiding-center description of the energetic particles
\cite{Todo1998,Todo2006,Todo2019Review}. A distinct class of beam-driven
Alfv\'en eigenmodes appears at frequencies comparable to the ion cyclotron
frequency \cite{Fredrickson2001,Heidbrink2025III}. The observations relevant
to the present study span $0.3\lesssim f/f_{ci}\lesssim1.1$, where $f$ is the
mode frequency and $f_{ci}$ is the on-axis deuteron cyclotron frequency
\cite{Heidbrink2006}. This class includes compressional Alfv\'en eigenmodes
(CAEs) and global Alfv\'en eigenmodes (GAEs). CAEs are fast-magnetosonic
cavity modes with a large $\delta B_\parallel$
\cite{Liu2023CAE,Gorelenkov2002CAE}, while GAEs have primarily shear
Alfv\'en polarization and are often localized near extrema of the shear
Alfv\'en continuum \cite{Appert1982,Mahajan1983}. Both can be driven by the
beam anisotropy through the Doppler-shifted cyclotron resonance
\cite{Lestz2020,Belova2003EPS}.

Sub-cyclotron-frequency Alfv\'en instabilities were frequently observed during
neutral-beam heating in the National Spherical Torus Experiment (NSTX).
In the low magnetic field of NSTX, the energetic-particle speed reached two to
four times the Alfv\'en speed, and the anisotropic energetic-particle
distribution provided free energy for these instabilities
\cite{Fredrickson2001}. Related activity has also been observed in the NSTX
Upgrade (NSTX-U) \cite{Fredrickson2017}.

In order to investigate these instabilities in a conventional-aspect-ratio
tokamak, DIII-D experiments were performed at a reduced toroidal field of
$0.6$~T, so that the ratio of the energetic-particle speed to the Alfv\'en
speed would be comparable to that in NSTX. Sub-cyclotron-frequency modes, which
peaked near $2.5$~MHz in the laboratory frame, were observed and initially
interpreted as CAEs. The toroidal mode number was not measured directly but was
estimated as $n=-16\pm5$ from the correlation between changes in the mode
frequency and in the plasma rotation over twelve discharges. Here, the
negative sign denotes propagation counter to the beam-injection direction and
the plasma rotation. The activity was most robust for beam injection
speeds above about $1.3$ times the local Alfv\'en speed near $R=2.10$~m and
injection energies above about $55$~keV.
No anomalous fast-ion transport was resolved in the volume-averaged neutron
rate, which agreed with the classical prediction of the TRANSP code within the
experimental uncertainty of $15\%$ \cite{Heidbrink2006}.
However, such a global measurement does not exclude the redistribution of a
small population of resonant particles. In simulations with the hybrid code
HYM, the modes with $f/f_{ci}\sim0.6$ in this low-field case were later
identified as counter-propagating GAEs with primarily shear polarization in the
core and a dominant compressional component at the plasma edge
\cite{Belova2022}.
In complementary DIII-D experiments, GAEs driven by sub-Alfv\'enic energetic
particles were identified in this frequency range, and a finite
beam-injection-rate threshold for their excitation was demonstrated
\cite{Tang2021}.

A common excitation mechanism for CAEs and GAEs is the Doppler-shifted
cyclotron resonance,
$\omega-k_\parallel v_\parallel-\mathbf{k}_\perp\cdot\mathbf{v}_d=l\Omega_{ci}$,
where $\omega$ is the mode angular frequency, $k_\parallel$ and
$\mathbf{k}_\perp$ are the parallel wavenumber and perpendicular wavevector,
$v_\parallel$ and $\mathbf{v}_d$ are the parallel and drift velocities of the
energetic particle, $l$ is the integer cyclotron harmonic and $\Omega_{ci}$ is
the local deuteron cyclotron angular frequency \cite{Lestz2020}.
The $l\ne0$ cyclotron resonances are excluded from the low-frequency
guiding-center approximation because the gyromotion is averaged out
\cite{Littlejohn1981,WhiteChance1984}.
Therefore, the gyrophase response must be retained for these resonances,
either in a full-orbit description \cite{Lestz2021} or in a high-frequency gyrokinetic
formulation \cite{Kolesnikov2007}.

HYM provides an independent reference for linear validation.
The full-orbit $\delta f$ model of HYM has been applied to beam-driven CAEs
in NSTX \cite{Belova2017} and GAEs in NSTX-U \cite{Belova2019}.
For the low-field DIII-D case, the observed mode frequency and estimated
toroidal mode number were reproduced in linearized HYM simulations with a
one-fluid magnetohydrodynamic (MHD) model for the bulk plasma. The most
unstable mode was found near $n=-16$ and had a near-axis structure dominated
by harmonics with small poloidal mode numbers $|m|$ \cite{Belova2022}.
The linear properties of this DIII-D mode were established in these simulations, while its
nonlinear evolution and energetic-particle redistribution remain to be
investigated.
In nonlinear HYM simulations for NSTX-U, the changes in the energy,
magnetic moment and toroidal canonical momentum of resonant particles
followed the relations implied by two approximate invariants, and the
redistribution was primarily in velocity space \cite{Belova2024}.
The unstable pitch-angle and frequency ranges depend on beam injection
velocity and anisotropy, and GAEs can be excited over a wider parameter range
than CAEs \cite{Lestz2020,Lestz2021}.
The purpose of this study is to investigate the nonlinear evolution of this
DIII-D mode.

In the previous full-orbit MEGA implementation, the energetic particles were
advanced as full orbits, while the equilibrium
distribution in the $\delta f$ weight equation was evaluated from
reconstructed guiding-center variables, with the toroidal canonical momentum
approximated by its poloidal-flux term \cite{LiCPC}. In this work, these
variables are replaced by the particle energy, an adiabatic pitch-angle
variable and the toroidal canonical momentum of the unperturbed equilibrium
evaluated without a guiding-center approximation. We also retain the
wave-induced magnetic-moment change, through which the pitch-angle gradient
of the equilibrium distribution contributes to the $l\ne0$ cyclotron
resonance. We combine the toroidal-canonical-momentum dependence used in the
HYM benchmark \cite{Belova2022,Belova2003} with the anisotropic slowing-down
distribution in velocity space, and couple the full-orbit particle current to
nonlinear MHD to follow the instability from linear growth through
saturation.

The full-orbit $\delta f$ model and its coupling to nonlinear MHD are
described in section~\ref{sec:model}. Section~\ref{sec:gae} is devoted to the
linear benchmark against HYM calculations and experimental observations.
The nonlinear dynamics are examined in section~\ref{sec:gae-nonlinear}
through resonant-particle analysis and energetic-particle redistribution.
A summary is given in section~\ref{sec:conclusion}, where model extensions are
outlined.

\section{Simulation model}
\label{sec:model}

MEGA is a kinetic--MHD hybrid code in which the bulk plasma is described by a
one-fluid nonlinear MHD model and the energetic particles are simulated
kinetically \cite{Todo1998,TodoModel2021,MEGAGitHub}. The energetic particles
are advanced with the Newton--Lorentz equations implemented previously
\cite{LiCPC}. In the full-orbit $\delta f$ module developed in this work, the $\delta f$ weights
are evaluated from the particle energy, the toroidal canonical momentum of the
unperturbed equilibrium and an adiabatic pitch-angle variable. The
wave-induced magnetic-moment change is retained in the weight evolution, so
that the pitch-angle gradient of the equilibrium distribution contributes to
the Doppler-shifted cyclotron interaction. The particle pusher, weight
evolution, energetic-particle equilibrium distribution function and current
coupling are described in this section.

\subsection{Full-orbit particle dynamics}
\label{sec:model:pusher}

The energetic particles are deuterons with mass $m_h$ and charge $e_h=Z_h e$,
where $Z_h=1$ and $e$ is the elementary charge. The computational particles
(markers) follow the Newton--Lorentz equations of motion in the total magnetic
field and the ideal electric field $\mathbf{E}$,
\begin{align}
\frac{\mathrm{d}\mathbf{x}}{\mathrm{d}t}&=\mathbf{v},
\label{eq:eom_x}\\
m_h\,\frac{\mathrm{d}\mathbf{v}}{\mathrm{d}t}
   &=e_h\left(\mathbf{E}+\mathbf{v}\times\mathbf{B}\right),
\label{eq:eom}
\end{align}
where $\mathbf{x}$ and $\mathbf{v}$ are the particle position and velocity,
$\mathbf{B}=\mathbf{B}_{\mathrm{eq}}+\delta\mathbf{B}$ is the total magnetic field, and
$\mathbf{B}_{\mathrm{eq}}$ and $\delta\mathbf{B}$ are its equilibrium and perturbed parts.
We use $B=|\mathbf{B}|$, $\mathbf{b}=\mathbf{B}/B$, $v=|\mathbf{v}|$ and
$v_\parallel=\mathbf{v}\cdot\mathbf{b}$. We assume a vanishing
equilibrium electric field. The markers experience
$\mathbf{E}=-\mathbf{V}\times\mathbf{B}=\delta\mathbf{E}$, where $\mathbf{V}$
is the bulk-plasma velocity.

The Boris pusher \cite{Boris1970}, a volume-preserving algorithm
\cite{Qin2013}, is used in Cartesian coordinates in all simulations. In each
time step $\Delta t$, the velocity undergoes a half-step
electric-field acceleration, a magnetic rotation and a second half-step
electric-field acceleration,
\begin{align}
\mathbf{v}^- &= \mathbf{v}^{N-1/2}+\frac{e_h\Delta t}{2m_h}\mathbf{E},
\label{eq:boris1}\\
\mathbf{v}^+ &= \mathbf{v}^-
   +\left(\mathbf{v}^-+\mathbf{v}^-\times\mathbf{t}\right)\times\mathbf{s},
\label{eq:boris2}\\
\mathbf{v}^{N+1/2} &= \mathbf{v}^+ +\frac{e_h\Delta t}{2m_h}\mathbf{E},
\label{eq:boris3}
\end{align}
where $N$ is the time-step index,
$\mathbf{t}=(e_h\Delta t/2m_h)\mathbf{B}$ and
$\mathbf{s}=2\mathbf{t}/(1+|\mathbf{t}|^2)$. Position and velocity are then
transformed between Cartesian coordinates and the cylindrical $(R,\phi,Z)$
frame of the field solver. The pusher is taken from the previous
implementation, while the direct current
deposition of section~\ref{sec:model:coupling} is specific to the present
implementation.

The time step is
$\Delta t=0.01\,\omega_{ci}^{-1}$, where
$\omega_{ci}=e_h B_0/m_h$ is the on-axis deuteron cyclotron angular frequency
and $B_0$ is the on-axis equilibrium field strength. The resistive electric field is excluded from the particle advance and
weight evolution \cite{Todo2025}. The energetic-particle current is
accumulated once per time step.

\subsection{Full-orbit \texorpdfstring{$\delta f$}{delta-f} weight scheme}
\label{sec:model:weight}

We write the energetic-particle distribution function as $F_0+\delta f$ and
apply the $\delta f$ particle-in-cell method \cite{Candy1996}, as implemented in
MEGA. The markers are loaded uniformly in
$(R,\phi,Z,v^3,v_\parallel/v,\vartheta)$ space, where $\vartheta$ is the
gyrophase. The weight of each marker is defined as
\begin{equation}
w_j=V_{\mathrm{s},j}\,\delta f_j ,
\label{eq:wdef}
\end{equation}
where $j$ is the marker index and $V_{\mathrm{s},j}$ is the phase-space volume
represented by marker $j$. According to Liouville's theorem,
$V_{\mathrm{s},j}$ is constant in time. For this uniform loading,
$V_{\mathrm{s},j}$ is proportional to $R_j(t{=}0)$ and includes a common
normalization factor set by the prescribed beam density, so that $F_0$ and
$\delta f$ below are given in the same normalized units.
The equilibrium distribution function is $F_0(E,\Lambda,p_\phi)$. Here, $E$
and $p_\phi$ are invariants of the unperturbed static, axisymmetric
equilibrium, while $\Lambda$ is adiabatically conserved.
These variables are evaluated from the particle position and velocity, without
reconstructing the guiding-center position:
\begin{align}
E &=\tfrac12 m_h |\mathbf{v}|^2,
\label{eq:energy}\\
\mu_0 &=\frac{m_h v_\perp^2}{2B},
\label{eq:mu0}\\
\mu &=\mu_0+\mu_1,
\label{eq:mu}\\
\Lambda &=\frac{\mu B_0}{E},
\label{eq:lambda}
\end{align}
where $v_\perp^2=|\mathbf{v}|^2-(\mathbf{v}\cdot\mathbf{b})^2$.
Here, $\mu_1$ is the first-order correction to $\mu_0$ associated with the
spatial variation of the magnetic-field strength and direction over a
gyro-orbit.

\begin{samepage}
In the unperturbed equilibrium, where
$\mathbf{B}=\mathbf{B}_{\mathrm{eq}}$ and $\mathbf{E}=0$, this
first-order correction is given by
\cite{Littlejohn1981,Littlejohn1983}
\begin{equation}
\begin{aligned}
\mu_1=\frac{m_h}{\Omega_{ci}B}\Bigg\{&
\frac{v_\perp^2v_\parallel}{4}
\left[3\widehat{\mathbf{c}}\cdot
\bigl((\widehat{\mathbf{a}}\cdot\nabla)\mathbf{b}\bigr)
-\widehat{\mathbf{a}}\cdot
\bigl((\widehat{\mathbf{c}}\cdot\nabla)\mathbf{b}\bigr)\right]
\\
&+v_\perp v_\parallel^2\,
\widehat{\mathbf{a}}\cdot\boldsymbol{\kappa}
+\frac{v_\perp^3}{2B}\,
\widehat{\mathbf{a}}\cdot\nabla B\Bigg\},
\end{aligned}
\label{eq:mu1}
\end{equation}
\end{samepage}
where $\Omega_{ci}=e_hB/m_h$,
$\widehat{\mathbf{c}}=(\mathbf{v}-v_\parallel\mathbf{b})/v_\perp$,
$\widehat{\mathbf{a}}=\mathbf{b}\times\widehat{\mathbf{c}}$ and
$\boldsymbol{\kappa}=(\mathbf{b}\cdot\nabla)\mathbf{b}$ is the magnetic-field
curvature. All magnetic-field quantities and their spatial derivatives in
equation~\eqref{eq:mu1} are evaluated at the particle position; the directional
derivatives act only on the following magnetic-field quantities.
With this correction, $\mu$ and hence
$\Lambda$ are adiabatically conserved to first order in the unperturbed
equilibrium, and the residual variation is a higher-order truncation error.
The toroidal canonical momentum of the unperturbed axisymmetric equilibrium is
\begin{equation}
p_\phi = m_h R v_\phi + e_h\,\psi(R,Z),
\label{eq:pphi}
\end{equation}
where $v_\phi=\mathbf{v}\cdot\mathbf{e}_\phi$ is the particle toroidal velocity,
$\mathbf{e}_\phi$ is the toroidal unit vector and $\psi$ is the equilibrium
poloidal flux per radian at the particle position. The explicit form of $F_0$
is given in section~\ref{sec:model:F0}. The particle weight evolves according
to \cite{LiCPC,Todo2025}
\begin{equation}
\frac{\mathrm{d}w_j}{\mathrm{d}t}=-V_{\mathrm{s},j}\!\left[
   \frac{\mathrm{d}E_j}{\mathrm{d}t}\frac{\partial F_0}{\partial E}
  +\frac{\mathrm{d}\Lambda_j}{\mathrm{d}t}\frac{\partial F_0}{\partial\Lambda}
  +\frac{\mathrm{d}p_{\phi,j}}{\mathrm{d}t}\frac{\partial F_0}{\partial p_\phi}
   \right].
\label{eq:weight}
\end{equation}
The electromagnetic perturbations change $E$, $p_\phi$ and $\Lambda$ away
from their unperturbed values, and the rates of change are evaluated directly from
the full orbit. The time evolution of the particle energy and the toroidal
canonical momentum is given by
\begin{align}
\frac{\mathrm{d}E_j}{\mathrm{d}t}
   &=e_h\,\mathbf{v}_j\cdot\mathbf{E}(\mathbf{x}_j),
\label{eq:depsdt}\\
\frac{\mathrm{d}p_{\phi,j}}{\mathrm{d}t}
   &=e_h R_j\!\left[(\mathbf{E}(\mathbf{x}_j))_\phi
   +(\mathbf{v}_j\times\delta\mathbf{B}(\mathbf{x}_j))_\phi\right],
\label{eq:dpphidt}
\end{align}
where the right-hand sides are the power delivered by $\mathbf{E}$ to the
particle and $R_j$ times the toroidal component of the perturbed Lorentz force,
respectively. On the other hand, in the guiding-center formulation,
$\mathrm{d}E/\mathrm{d}t$ is evaluated with the parallel and magnetic-drift
guiding-center velocities.

The main difference from the low-frequency guiding-center formulation lies in
the pitch-angle term. Since $\Lambda=\mu B_0/E$, we have
\begin{equation}
\frac{\mathrm{d}\Lambda_j}{\mathrm{d}t}
   =\frac{B_0}{E_j}\,\frac{\mathrm{d}\mu_j}{\mathrm{d}t}
   -\frac{\mu_j B_0}{E_j^2}\,
      \frac{\mathrm{d}E_j}{\mathrm{d}t},
\label{eq:dlambda}
\end{equation}
which contains both the magnetic-moment change and the energy change. In the
guiding-center formulation, $\mathrm{d}\mu/\mathrm{d}t=0$ is assumed for
$\omega\ll\Omega_{ci}$. However, for the sub-cyclotron
frequency studied in this work, the wave can change $\mu$ through the
cyclotron resonance. Therefore, we retain
\begin{equation}
\frac{\mathrm{d}\mu_j}{\mathrm{d}t}
   =\frac{\mathrm{d}}{\mathrm{d}t}\!\left(\mu_{0,j}+\mu_{1,j}\right),
\label{eq:dmu}
\end{equation}
where the right-hand side is evaluated at each time step from the change
in $\mu_{0,j}+\mu_{1,j}$ along the resolved gyromotion. With this term, the
$l\ne0$ cyclotron resonance is retained in the pitch-angle contribution to
equation~\eqref{eq:weight}. The $p_\phi$-gradient contribution accounts for
the spatial profile.

\subsection{Anisotropic energetic-particle equilibrium distribution function}
\label{sec:model:F0}

We combine the $p_\phi$ dependence used in the HYM benchmark
\cite{Belova2022,Belova2003} with the anisotropic slowing-down distribution in
velocity space used in the previous full-orbit implementation in MEGA
\cite{LiCPC}. Since the prompt-loss and orbit-existence boundaries in $p_\phi$
depend on speed, the resulting $F_0$ is not strictly separable:
\begin{equation}
F_0 = h(p_\phi,v)\,g(E,\Lambda),
\label{eq:F0}
\end{equation}
where $v=|\mathbf{v}|=\sqrt{2E/m_h}$ is the particle speed. The two factors
are given by
\begin{align}
h(p_\phi,v) &= \left[\frac{p_\phi-p_{\phi\min}(v)}
   {p_{\phi\max}(v)-p_{\phi\min}(v)}\right]^{\alpha},
   \quad p_{\phi\min}(v)<p_\phi<p_{\phi\max}(v),
\label{eq:hpphi}\\[4pt]
g(E,\Lambda) &= \frac{C(v)}{v^{3}+v_c^{3}}\,
   \exp\!\big[-(\Lambda-\Lambda_0)^2/\Delta\Lambda^2\big],\qquad
   C(v)=\tfrac{1}{2}\operatorname{erfc}\!\left(\frac{v-v_0}{\Delta v}\right),
\label{eq:gvel}
\end{align}
where the power is $\alpha=2$. Outside this range, $h=0$ for
$p_\phi\le p_{\phi\min}(v)$ and $h=1$ for $p_\phi\ge p_{\phi\max}(v)$.
Here, $p_{\phi\min}(v)$ and $p_{\phi\max}(v)$ are the approximate prompt-loss
and orbit-existence boundaries used in the HYM benchmark, respectively.
The speed dependence of these boundaries is retained in
$\partial F_0/\partial E$, which therefore contains the derivatives of both
$h$ and $g$.
The factor $g$ is the product of a slowing-down distribution with critical
velocity $v_c=v_0/2$, a cutoff of width $\Delta v=0.05\,v_0$ at the injection
speed $v_0$, and a Gaussian function of the pitch-angle variable with
$\Lambda_0=0.75$ and $\Delta\Lambda=0.2$. The form of $g$ follows the previous
full-orbit implementation, while the parameters are taken from the HYM
benchmark. The distribution functions in MEGA and HYM have the
same $p_\phi$ dependence and key dimensionless energetic-particle parameters,
but they are not identical. In particular, the cutoff factor in HYM is unity
below $v_0$ and has a Gaussian tail above $v_0$.

\begin{figure}[!htbp]
\centering
\includegraphics[width=\textwidth]{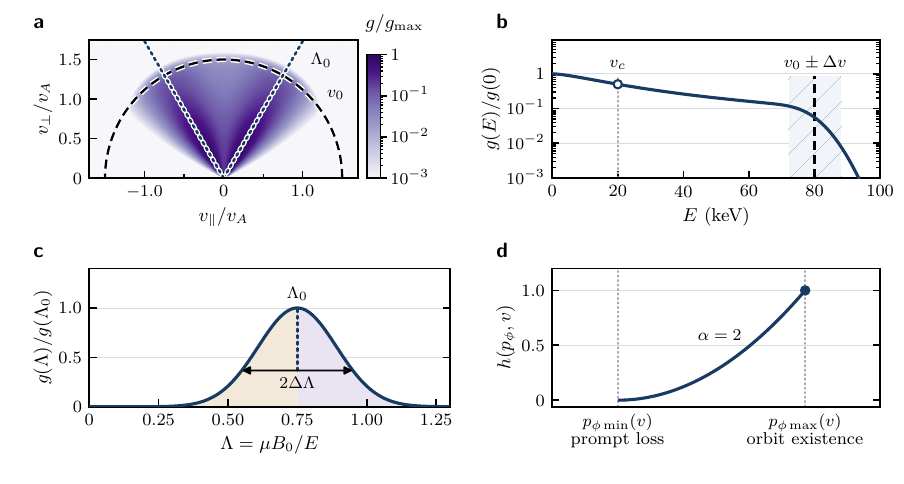}
\caption{Profiles of the factors $h$ and $g$ of the equilibrium distribution
function, given by equations~\eqref{eq:hpphi} and \eqref{eq:gvel},
respectively.
(a) Normalized velocity-space factor $g/g_{\max}$ at $B=B_0$ with the velocities normalized by the
on-axis Alfv\'en speed $v_A$, evaluated with
the leading-order relation $\Lambda=v_\perp^2/v^2$ for this illustration.
The dashed semicircle and the dotted rays indicate $v=v_0$ and
$\Lambda=\Lambda_0$, respectively.
(b) Energy dependence of $g$ at fixed $\Lambda$, normalized by its zero-energy
limit. The open circle and the dotted line indicate $v=v_c$. The dashed
line and the hatched band indicate $v=v_0$ and $v_0\pm\Delta v$, respectively.
The energy scale is set by the injection energy $E_{\mathrm{inj}}=80$~keV for the DIII-D case.
(c) Pitch-angle dependence of $g$ at fixed energy, normalized by its peak.
The arrow indicates the $1/e$ width $2\Delta\Lambda$. The tinted areas
below and above $\Lambda_0$ indicate positive and negative
$\partial g/\partial\Lambda$, respectively.
(d) Canonical-momentum factor $h$ at fixed speed between $p_{\phi\min}(v)$ and
$p_{\phi\max}(v)$.}
\label{fig:equilibrium_distribution}
\end{figure}

The profiles of the two factors defining $F_0$ are shown in
figure~\ref{fig:equilibrium_distribution}. At fixed pitch angle, $g$
decreases with energy and drops rapidly near the injection speed $v_0$. The
Gaussian function in $g$ peaks at $\Lambda_0=0.75$, and
$\partial g/\partial\Lambda$ is positive below $\Lambda_0$ and negative above
$\Lambda_0$. At fixed speed, $h$ increases quadratically from the prompt-loss
boundary to the orbit-existence boundary. Both the pitch-angle gradient and
the steep energy dependence near the cutoff can contribute to the resonant
response through the corresponding terms of equation~\eqref{eq:weight}.

\subsection{Current coupling to nonlinear MHD}
\label{sec:model:coupling}

The energetic particles are coupled to the bulk plasma through the
current-coupling scheme. The bulk plasma is described by the one-fluid
nonlinear MHD equations \cite{Todo2025},
\begin{align}
\frac{\partial\rho}{\partial t}
   &=-\nabla\cdot(\rho\mathbf{V})+\nu_n\nabla^2(\rho-\rho_{\mathrm{eq}}),
\label{eq:mhdrho}\\
\rho\frac{\partial}{\partial t}\mathbf{V}
   &=-\rho\mathbf{V}\cdot\nabla\mathbf{V}-\nabla P
   +\left(\mathbf{j}-\mathbf{j}_h\right)\times\mathbf{B}
   \notag\\
   &\quad+\frac{4}{3}\nabla(\nu\rho\nabla\cdot\mathbf{V})
   -\nabla\times(\nu\rho\boldsymbol{\omega}),
\label{eq:mhdmom}\\
\frac{\partial P}{\partial t}
   &=-\nabla\cdot(P\mathbf{V})
   -(\Gamma-1)P\nabla\cdot\mathbf{V}
   \notag\\
   &\quad+(\Gamma-1)\left[\nu\rho|\boldsymbol{\omega}|^2
   +\frac{4}{3}\nu\rho(\nabla\cdot\mathbf{V})^2
   +\eta\mathbf{j}\cdot(\mathbf{j}-\mathbf{j}_{\mathrm{eq}})\right]
   \notag\\
   &\quad+\chi\nabla^2(P-P_{\mathrm{eq}}),
\label{eq:mhdp}\\
\frac{\partial\mathbf{B}}{\partial t}
   &=-\nabla\times\mathbf{E}^{*},\qquad
   \mathbf{j}=\frac{1}{\mu_{\mathrm{vac}}}\nabla\times\mathbf{B},\qquad
   \mathbf{b}=\mathbf{B}/B,
\label{eq:mhdfaraday}\\
\mathbf{E}^{*}&=-\mathbf{V}\times\mathbf{B}
   +\eta(\mathbf{j}-\mathbf{j}_{\mathrm{eq}}),
\label{eq:ohm}
\end{align}
The electric field $\mathbf{E}^{*}$ in equation~\eqref{eq:ohm} includes both
the ideal field $\mathbf{E}=-\mathbf{V}\times\mathbf{B}$ and the resistive
term $\eta(\mathbf{j}-\mathbf{j}_{\mathrm{eq}})$.
The full field $\mathbf{E}^{*}$ enters Faraday's law,
equation~\eqref{eq:mhdfaraday}, and the corresponding resistive heating is
retained in equation~\eqref{eq:mhdp}.
In these equations,
$\rho$, $\mathbf{V}$ and $P$ are the bulk mass density, velocity and
thermal pressure, respectively, $\mathbf{B}$ is the magnetic field,
$\boldsymbol{\omega}=\nabla\times\mathbf{V}$ is the vorticity,
$\mu_{\mathrm{vac}}$ is the vacuum permeability and $\Gamma=5/3$ is the
adiabatic index. Here, $\mathbf{j}_h$ is the effective beam-deuteron
current excluding the $\mathbf{E}\times\mathbf{B}$ drift current. The subscript
`eq' represents the equilibrium quantities. The small artificial viscosity and
resistivity introduced for numerical stability are $\nu=10^{-6}\,v_A R_0$ and
$\eta=10^{-6}\,\mu_{\mathrm{vac}} v_A R_0$, where $v_A$ is the reference
on-axis Alfv\'en speed and $R_0$ is the geometric major radius. The density
and pressure diffusivities are switched off ($\nu_n=\chi=0$) in all
simulations of this work. Equations~\eqref{eq:mhdrho}--\eqref{eq:ohm} are
solved on a structured cylindrical $(R,\phi,Z)$ grid with fourth-order centered
finite differences and explicit fourth-order Runge--Kutta time integration
\cite{LiCPC}.

The perturbation $\delta\mathbf{j}_h$ of the effective current $\mathbf{j}_h$
in equation~\eqref{eq:mhdmom} is evaluated from the full-orbit velocity moment,
\begin{equation}
e_h\int\mathbf{v}\,\delta f\,\mathrm{d}^3v
   \approx e_h\sum_j \mathbf{v}_j\,w_j\,S(\mathbf{x}-\mathbf{x}_j),
\label{eq:deltaJ}
\end{equation}
where $S$ is the trilinear shape function normalized so that
$\int S(\mathbf{x}-\mathbf{x}_j)\,\mathrm{d}^3x=1$. The
$\mathbf{E}\times\mathbf{B}$ drift current is removed from this moment during
deposition. In the guiding-center MEGA model, the energetic-particle current is evaluated
from the parallel and perpendicular pressure moments and their spatial
derivatives \cite{Todo2025}. On the other hand, in direct deposition, the
current is evaluated directly from the marker contributions
$e_h\,\mathbf{v}_j w_j$ to the first velocity moment, and the pressure moments and their
spatial derivatives, which can amplify sampling noise, are avoided.

\section{Linear benchmark}
\label{sec:gae}

We apply the full-orbit $\delta f$ formulation to a low-field DIII-D plasma in
which sub-cyclotron-frequency Alfv\'en eigenmodes were observed
\cite{Heidbrink2006}. The energetic-particle parameters of this plasma were
chosen for similarity to NSTX, and a beam-driven counter-propagating GAE was
identified in a linearized HYM calculation \cite{Belova2022}. We compare the
linear growth rates, frequencies and mode structure with the HYM results and
experimental observations. Frequencies are normalized by $\omega_{ci}$, with
$f_{ci}=\omega_{ci}/2\pi$, and growth rates are quoted as
$\gamma/\omega_{ci}$.

\subsection{Equilibrium and energetic-particle parameters}
\label{sec:gae-params}

The axisymmetric equilibrium is modeled on DIII-D discharge \#120190 at
$t=0.26$~s and is evolved with the one-fluid model of
section~\ref{sec:model:coupling}. The equilibrium has $R_0/a=2.9$, elongation
$\kappa=1.8$ and zero triangularity, and the safety factor increases
monotonically from $q_0=1.05$ to $q_a=5.49$. Since the mass density is
uniform, the local Alfv\'en speed is proportional to $|\mathbf{B}_{\mathrm{eq}}|$. The
peak total beta is $0.09$. The experimental parameters used only for
dimensional conversion are the on-axis magnetic field strength $0.6$~T, the
uniform background electron density $n_e=2.5\times10^{19}$~m$^{-3}$ and the
minor radius $a=0.56$~m \cite{Heidbrink2006,Belova2022}. The field strength
gives $f_{ci}=4.57$~MHz. The geometric major radius is
$R_0=2.9a\approx1.62$~m. With the analytic, up--down-symmetric boundary and
the Shafranov shift, the magnetic axis is located at
$R_{\mathrm{ax}}\approx1.73$~m.

The beam deuterons are initialized with the anisotropic slowing-down
distribution of equation~\eqref{eq:F0}, with $v_0/v_A=1.5$
($E_{\mathrm{inj}}=80$~keV), $v_c=v_0/2$, $\Delta v=0.05\,v_0$,
$\Lambda_0=0.75$ and $\Delta\Lambda=0.2$. The $p_\phi$ dependence of $F_0$ follows
the HYM benchmark distribution, and $n_b/n_e=0.04$ for the reference case.
Here, $n_b$ is the peak energetic-particle density. The
ratio $n_b/n_e$ is fixed at $0.04$ in the toroidal mode number scan and is the
only parameter varied in the density scan. We use $n=-16$ and $n_b/n_e=0.04$
in all subsequent mode-structure, resonance and nonlinear analyses. In each
simulation, the energetic-particle current perturbation is filtered to a
single toroidal mode number, while the $n=0$, $|n|$ and $2|n|$ harmonics are
retained in the MHD fields. Collisions are neglected, and no beam source or
sink is included.

\subsection{Toroidal mode number scan of growth rate and frequency}
\label{sec:gae-nscan}

\begin{figure}[!htbp]
\centering
\includegraphics[width=0.7\textwidth]{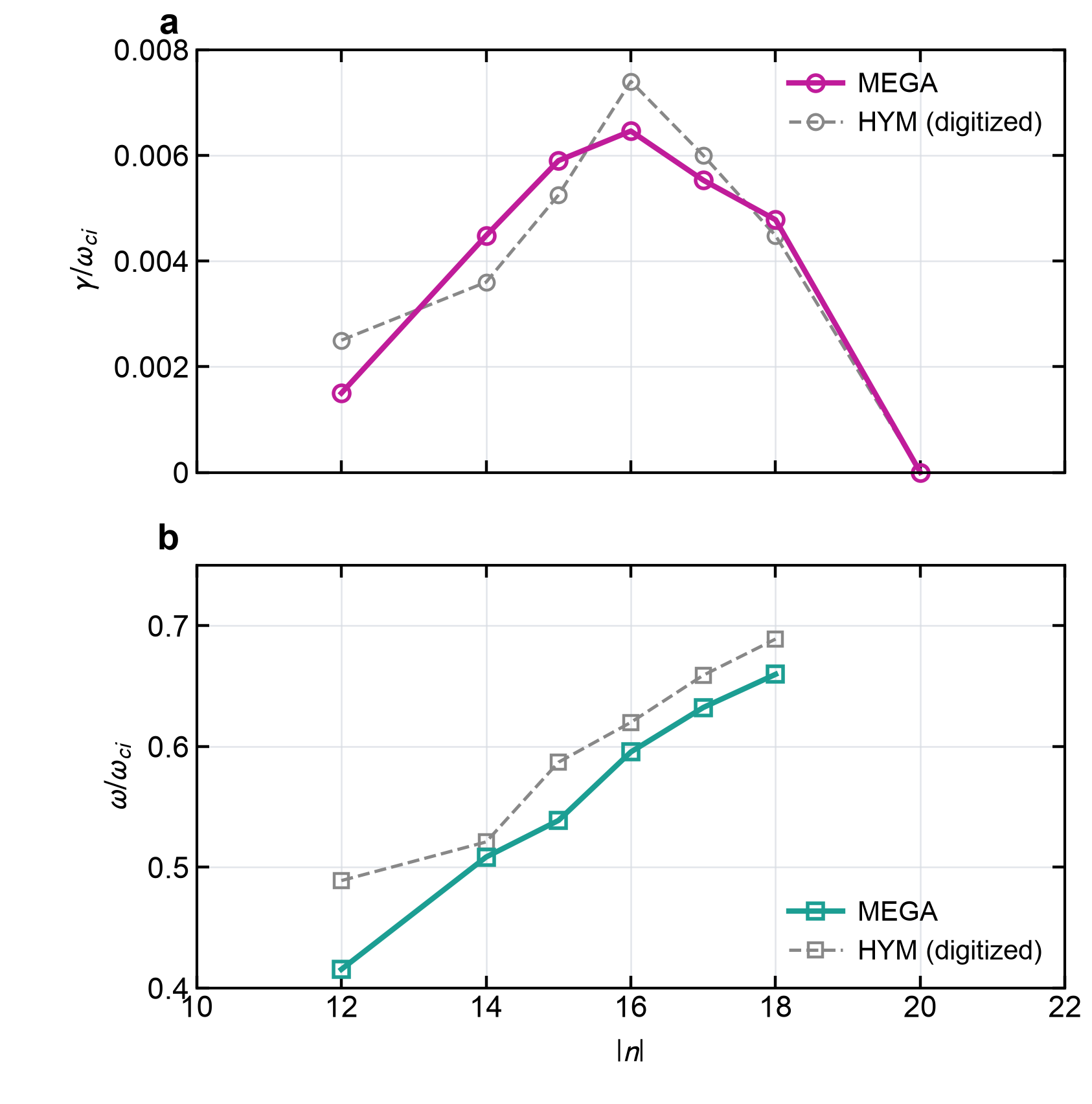}
\caption{(a) Linear growth rate and (b) real frequency of the beam-driven
counter-propagating GAE versus the toroidal mode number $|n|$ for
$n_b/n_e=0.04$. Magenta circles in (a) and teal squares in (b) represent the
MEGA results, and gray dashed curves represent the HYM values digitized from
figure~1 in \cite{Belova2022}. Both growth-rate curves peak at $|n|=16$.}
\label{fig:nscan}
\end{figure}

The MEGA and HYM results are compared in figure~\ref{fig:nscan} for the
sampled toroidal mode numbers. The growth rates are
evaluated during the exponential part of the linear growth phase, and the
frequencies are obtained from the temporal phases of the near-axis $m=0$ and
$m=1$ components. The growth rate is defined from the toroidal Fourier-mode
energy, $W_{|n|}\propto\exp(2\gamma t)$. The mode remains localized near the
magnetic axis and keeps its low-$|m|$ structure while its
frequency increases smoothly with $|n|$. Therefore, the same core-localized
mode can be tracked across the scan.
The MEGA growth rate peaks at $|n|=16$ and decreases to zero at $|n|=20$. At
the peak, $\gamma/\omega_{ci}=0.0065$ and $\omega/\omega_{ci}=0.595$. Since
the mode propagates counter to the beam-injection direction, the peak is at
$n=-16$ in the present sign convention.

For the $n=-16$ mode, the growth rate and frequency are both evaluated between
$t=0.045$ and $0.084$~ms, after the initial transient and before the departure
from exponential growth. The HYM growth rate digitized from figure~1(a) in
\cite{Belova2022} also peaks at $|n|=16$,
with $\gamma/\omega_{ci}\approx0.0074$, and decreases toward
$|n|=20$. The MEGA frequency increases from $0.416\,\omega_{ci}$ at $|n|=12$ to
$0.660\,\omega_{ci}$ at $|n|=18$, while the digitized HYM frequency increases
from about $0.49\,\omega_{ci}$ to $0.69\,\omega_{ci}$ in the same range.

At $|n|=16$, the MEGA frequency is about $4\%$ lower than the HYM value of
$0.62\,\omega_{ci}$. This difference is consistent with the larger major
radius of the magnetic axis in MEGA ($R_{\mathrm{ax}}=1.73$~m) than in HYM
($1.63$~m). For the near-axis mode with low $|m|$, the shear
Alfv\'en estimate $\omega/\omega_{ci}\approx|n|(v_A/\omega_{ci})/R_{\mathrm{ax}}$
with $v_A/\omega_{ci}\approx6.44$~cm gives $0.596$ for MEGA and $0.632$ for
HYM, which are close to the corresponding simulated frequencies.
The observed modes near $2.5$~MHz, $f/f_{ci}\approx0.55$ in the laboratory
frame, correspond to about $0.58$ in the plasma frame
\cite{Heidbrink2006,Belova2022}, and both simulated frequencies are close to
this plasma-frame value.

\subsection{Energetic-particle density scan and stability threshold}
\label{sec:gae-nbscan}

\begin{figure}[!htbp]
\centering
\includegraphics[width=0.7\textwidth]{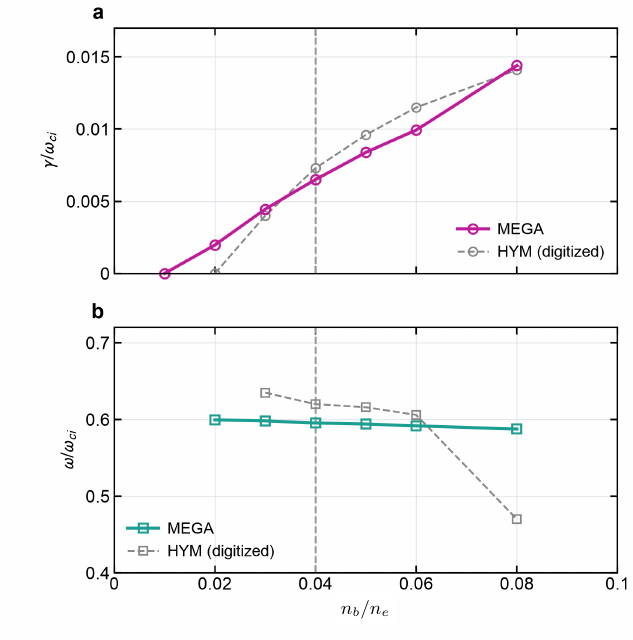}
\caption{(a) Growth rate and (b) frequency of the $n=-16$ mode versus the
energetic-particle density for a fixed distribution shape. Solid and gray dashed curves
represent the MEGA results and the digitized HYM
values \cite{Belova2022}, respectively. The HYM point for $n_b/n_e=0.08$ may belong to a
different eigenmode branch. The vertical dashed line indicates the reference
density $n_b/n_e=0.04$.}
\label{fig:nbscan}
\end{figure}

The energetic-particle density scan for $n=-16$ is shown in
figure~\ref{fig:nbscan}. The core-localized GAE is not detected for
$n_b/n_e=0.01$ within the resolution of the scan but is unstable from $0.02$ upward. This indicates that the
apparent threshold is located between these values.
Above threshold, the MEGA growth rate increases nearly linearly from
$\gamma/\omega_{ci}=0.0020$ for $n_b/n_e=0.02$ to $0.0144$ for $0.08$, while
the digitized HYM growth rate increases slightly sublinearly.
In a DIII-D beam-ramp experiment with
$B_{\mathrm{tor}}=1.28$~T, an $f/f_{ci}=0.58$ mode also became undetectable
below a finite threshold, and its power above the threshold was consistent
with the scaling $1-I_{\mathrm{th}}/I_{\mathrm{b}}$, where $I_{\mathrm{b}}$
is the beam injection rate and $I_{\mathrm{th}}$ is its threshold value
\cite{Tang2021}. Since that discharge had a different field and geometry,
this is a qualitative comparison rather than a numerical validation.

The frequency of the core-localized MEGA GAE decreases from
$\omega/\omega_{ci}=0.599$ for $n_b/n_e=0.02$ to $0.588$ for $0.08$.
The HYM frequency decreases from $\omega/\omega_{ci}=0.635$ to $0.606$ for
$n_b/n_e=0.03$--$0.06$ and then drops to about $0.47\,\omega_{ci}$ for
$0.08$. Modes with different poloidal or radial mode numbers may be excited
above $n_b/n_e=0.06$ in the HYM calculations \cite{Belova2022}.
Therefore, although the toroidal mode number remains $n=-16$, the HYM point
for $0.08$ may belong to a different eigenmode branch and is excluded from
the branch-matched comparison.

\subsection{Mode structure and polarization}
\label{sec:gae-pol}

\begin{figure}[!htbp]
\centering
\includegraphics[width=\textwidth]{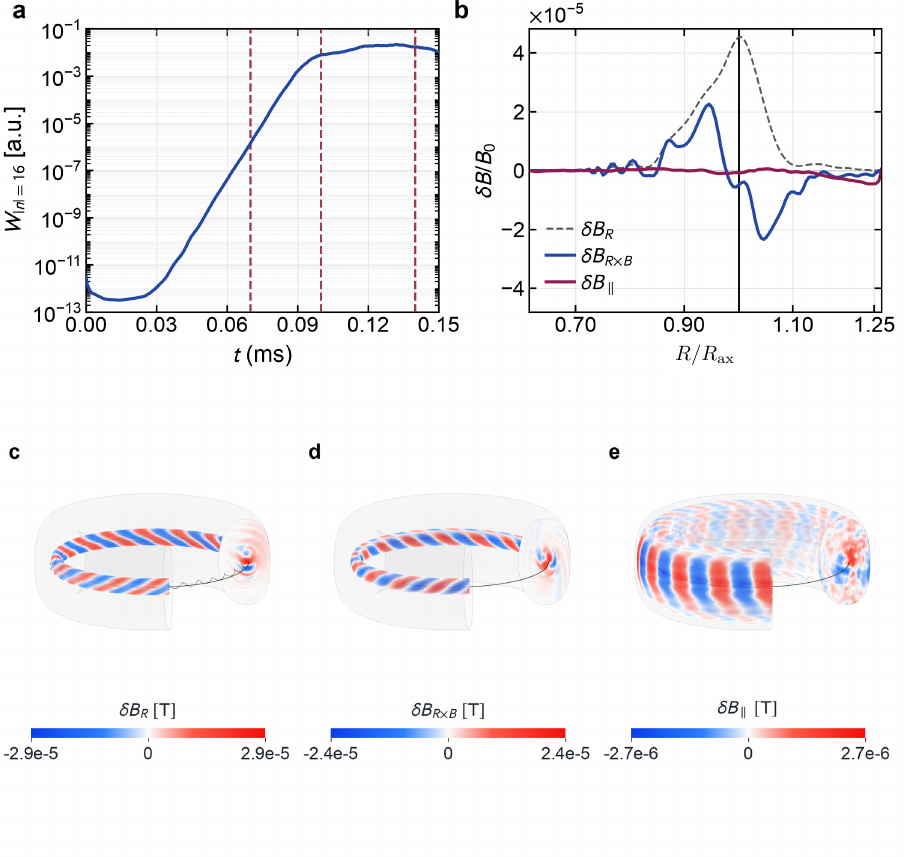}
\caption{Evolution and polarization of the $n=-16$ mode. (a) Fourier-mode
energy $W_{|n|=16}$ with dashed lines at
$t=0.07$, $0.10$ and $0.14$~ms. (b) $\delta B_R$, $\delta B_{R\times B}$ and
$\delta B_\parallel$ near the midplane at $t=0.07$~ms. The horizontal axis is
$R/R_{\mathrm{ax}}$, and the black vertical line indicates the magnetic axis.
(c)--(e) Three-dimensional structure of the same mode at $t=0.07$~ms for
$\delta B_R$ and $\delta B_{R\times B}$ on an inner pressure surface, and
$\delta B_\parallel$ on an outer surface. Red (blue) represents positive
(negative) perturbations. The smooth black curve follows the shifted magnetic
axis, and the helical curve in (c) is a test-particle orbit.}
\label{fig:modeevol}
\end{figure}

Mode polarization is the main discriminator between a GAE and a CAE\@.
Profiles of three components of $\delta\mathbf{B}$ near the midplane at
$t=0.07$~ms in the linear growth phase are shown in
figure~\ref{fig:modeevol}(b). The two shear (perpendicular) components are the
radial component $\delta B_R$ and the projection
$\delta B_{R\times B}\equiv
\delta\mathbf{B}\!\cdot\!(\mathbf{e}_R\times\mathbf{B}_{\mathrm{eq}})
/|\mathbf{e}_R\times\mathbf{B}_{\mathrm{eq}}|$,
and the compressional component is
$\delta B_\parallel=\delta\mathbf{B}\!\cdot\!\mathbf{B}_{\mathrm{eq}}/|\mathbf{B}_{\mathrm{eq}}|$,
where $\mathbf{e}_R$ is the unit vector along the major radius.
The profiles are normalized by the on-axis field $B_0$ and have peak
magnitudes of $4.54\times10^{-5}\,B_0$, $2.33\times10^{-5}\,B_0$ and
$4.49\times10^{-6}\,B_0$, respectively.
The mode is localized near the magnetic axis with dominant shear Alfv\'en
polarization in the core.
This indicates that the mode is a GAE \cite{Belova2022,Belova2019}.
In this profile, the compressional component is weak in the core and largest
near the plasma edge.
Since the magnetic measurements in the DIII-D experiment were limited to the plasma edge, this
structure can explain the strong compressional (toroidal-field) signal that
supported the initial CAE interpretation \cite{Heidbrink2006}.

The three-dimensional structure of the same $n=-16$ mode at $t=0.07$~ms is
shown in figures~\ref{fig:modeevol}(c)--(e). The smooth black curve follows
the shifted magnetic axis, and the low-$|m|$ structure is seen in the poloidal
cross sections. Quantitative amplitude and polarization comparisons are based
on figure~\ref{fig:modeevol}(b).

\FloatBarrier
\section{Nonlinear dynamics}
\label{sec:gae-nonlinear}

The mode energy $W_{|n|=16}$ is shown in figure~\ref{fig:modeevol}(a). It
increases exponentially until the growth slows near $t=0.09$~ms, reaches its
maximum near $t=0.13$~ms and then decreases. The analysis times are indicated by
dashed lines. The field profiles and energetic-particle response are sampled
at $t=0.07$~ms in the linear growth phase, particle displacements are examined
near $t=0.10$~ms in the nonlinear phase, and the phase-space distribution
obtained with all energetic-particle markers is evaluated at $t=0.14$~ms after
saturation.

\subsection{Resonant-particle analysis}
\label{sec:gae-resonance}

The Doppler-shifted cyclotron resonance between the energetic particles and the
GAE is resolved in the full-orbit formulation. All markers are ranked by
instantaneous $|\delta f|$ at $t=0.07$~ms, and the orbits of the highest-ranked
markers are recorded during $0.070$--$0.105$~ms. An average over one complete poloidal transit is represented by
$\langle\cdot\rangle$, except for the orbit frequencies defined below. In the
transit-averaged plots, the particle speed is evaluated from the averaged energy as
$v=\sqrt{2\langle E\rangle/m_h}$. The normalized toroidal canonical momentum
is $\bar p_\phi\equiv p_\phi/(e_h\psi_{\max})$, where $\psi_{\max}$ is the
maximum of the equilibrium poloidal flux.

Let $\langle\omega_\phi\rangle$, $\langle\omega_\theta\rangle$ and
$\langle\Omega_{ci}\rangle$ denote the toroidal, poloidal and local cyclotron
angular frequencies estimated from the first one to three complete poloidal
transits of each tracked marker, where
$\Omega_{ci}(\mathbf{x})=e_h|\mathbf{B}_{\mathrm{eq}}(\mathbf{x})|/m_h$. The $l=0$ bounce
and transit resonances are retained in a gyrophase-averaged guiding-center
formulation, while the full-orbit resonance condition also includes the
$l\ne0$ cyclotron harmonics,
\begin{equation}
\omega = n\langle\omega_\phi\rangle+p\langle\omega_\theta\rangle
        +l\langle\Omega_{ci}\rangle,
\label{eq:res}
\end{equation}
where $l$ is the cyclotron harmonic and $p$ is the poloidal resonance
number. For each tracked marker, $p$ is calculated from its orbit frequencies
as
\[
p=\frac{\omega-n\langle\omega_\phi\rangle-l\langle\Omega_{ci}\rangle}
        {\langle\omega_\theta\rangle}.
\]
In the following, we use the normal cyclotron resonance ($l=+1$),
through which passing ions drive counter-propagating GAEs \cite{Belova2022}.
For the orbits considered in this work, the $l=-1$ resonance curves are
outside the co-passing range.

\begin{figure}[!htbp]
\centering
\includegraphics[width=0.9\textwidth]{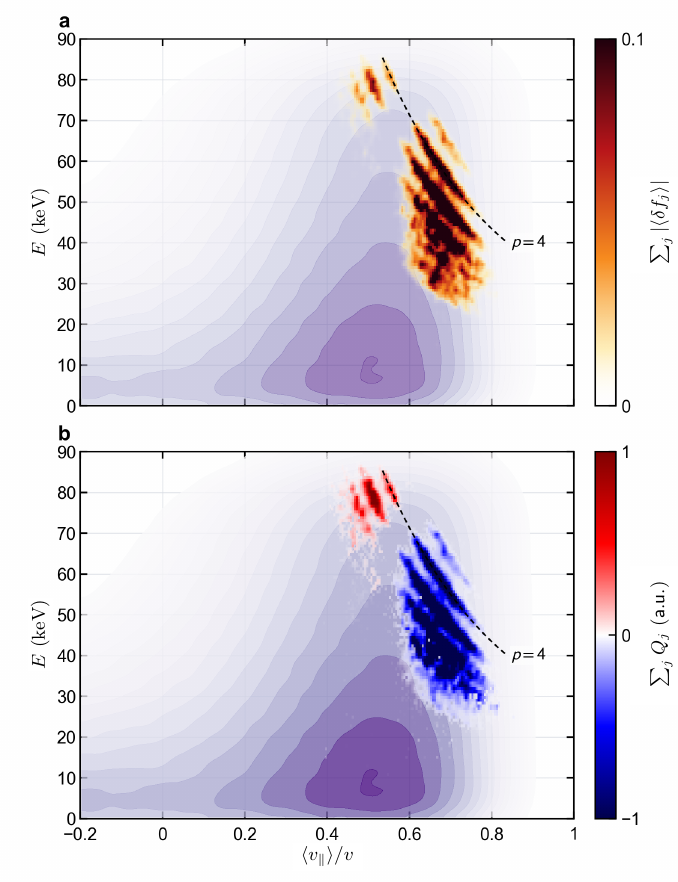}
\caption{Linear energetic-particle response in
$(\langle v_\parallel\rangle/v,E)$ space for the first $2\times10^4$ tracked
markers. Color represents the cell sum of (a) $|\langle\delta f\rangle|$ and
(b) the weighted energy transfer $Q_j$ (arbitrary units). In (b), blue and red
represent energy given to and taken from the wave, respectively. Dashed curves
represent the $p=4$ resonance as an example. The coordinates and
$\delta f$ are averaged over, and the transfer is integrated over, one
complete transit beginning near $t=0.07$~ms. The gray-purple background
represents the equilibrium distribution $F_0$ projected onto this plane.}
\label{fig:resmap}
\end{figure}

The cell sums of $|\langle\delta f\rangle|$ are shown in
figure~\ref{fig:resmap}(a). Several perturbation bands appear. These bands
indicate interaction with the GAE through different poloidal resonances. The
$p=4$ resonance curve, one of the strongest resonance bands, is shown as an
example and used for the particle-level analysis below.

The corresponding energy transfer during one poloidal transit is shown in
figure~\ref{fig:resmap}(b). The weighted particle contributions
\[
Q_j\equiv\int\frac{\mathrm{d}E_j}{\mathrm{d}t}\,w_j\,\mathrm{d}t
\]
are summed in each phase-space cell. Negative (positive) cell sums represent
energy transfer from the energetic particles to the wave (from the wave to the
energetic particles). The main driving region is located at
$\langle v_\parallel\rangle/v\gtrsim0.6$. Most of these particles have
$\Lambda<\Lambda_0=0.75$, where the pitch-angle profile in
figure~\ref{fig:equilibrium_distribution}(c) has a positive gradient. This
gradient provides free energy for the cyclotron resonance.

Appreciable perturbations also appear near the injection energy
$E_{\mathrm{inj}}=80$~keV and close to the pitch-angle maximum, where the
pitch-angle gradient is small. In this region, however, the velocity-space
factor $g$ decreases steeply with energy, as shown in
figure~\ref{fig:equilibrium_distribution}(b). Figure~\ref{fig:resmap}(b)
shows that these high-energy particles absorb wave energy.
Absorption by tail ions, with a stabilizing effect due to the steep negative
energy gradient above the injection energy, has also been reported in HYM
simulations \cite{Belova2022}.

\begin{figure}[!htbp]
\centering
% Correct the normalization label without altering the plotted image.
\includegraphics[width=0.85\textwidth]{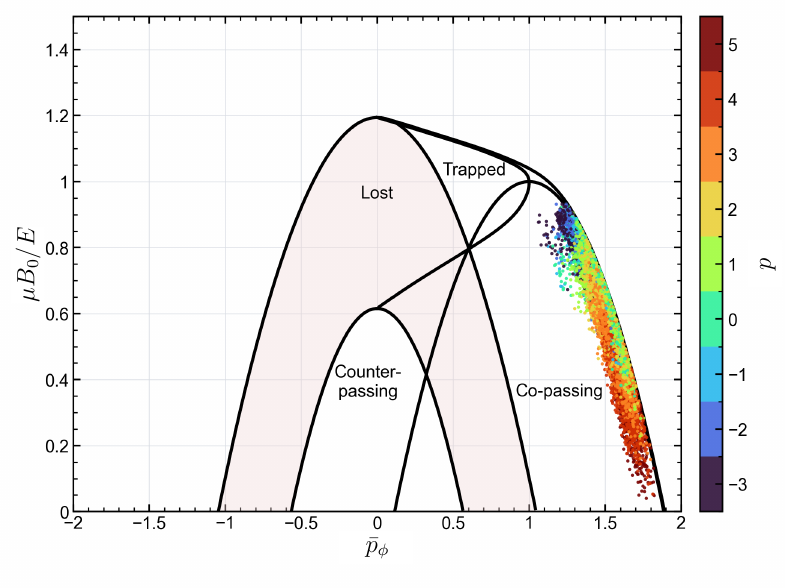}
\caption{Confined markers with $45\le E\le55$~keV among the first
$2\times10^4$ tracked markers in $(\bar p_\phi,\Lambda)$ space, where $\Lambda=\mu B_0/E$, at
$t=0.07$~ms. The markers with larger instantaneous $|\delta f|$ are drawn on
top. Black curves represent the boundaries of the labeled orbit regions, and
color represents $p$. The normalized momentum is
$\bar p_\phi=p_\phi/(e_h\psi_{\max})$.}
\label{fig:com}
\end{figure}

The tracked confined markers at $45$--$55$~keV are shown in
$(\bar p_\phi,\Lambda)$ space in figure~\ref{fig:com}. These markers are
located in the co-passing orbit region, and markers with successive poloidal
resonance numbers form an ordered sequence, in which $p$ increases toward
lower $\Lambda$ and larger $\bar p_\phi$. These co-passing ions interact
with the mode through several poloidal sideband resonances. This is consistent
with the passing-ion sideband resonances in the HYM calculation.
The lost, trapped and counter-passing orbit regions are
shown for reference. In the tracked interval ($0.070$--$0.105$~ms),
transitions between co-passing and co-going stagnation orbits (orbits that do
not encircle the magnetic axis and are not separated in figure~\ref{fig:com}) are
found among the first $4\times10^4$ tracked markers. However, no passing marker
in this set reaches $v_\parallel=0$ and becomes magnetically trapped.

For a perturbation with a single toroidal mode number and constant amplitude
and frequency, the wave--particle interaction approximately conserves
\begin{equation}
E'\equiv E-\frac{\omega}{n}\,p_\phi,
\label{eq:Eprime}
\end{equation}
which implies $\Delta E/\Delta p_\phi=\omega/n$
\cite{Todo2019Review,Todo2025}. For a cyclotron resonance with $l\ne0$, the
resonant changes in energy and magnetic moment satisfy
$\Delta(\mu B_0)/\Delta E=l\omega_{ci}/\omega$, which gives the single-wave
diffusion characteristic of the cyclotron resonance
\cite{Kaufman1972,KennelEngelmann1966,Stix1975}. This relation similarly
defines a second approximate invariant,
\begin{equation}
E''\equiv E-\frac{\omega\,\mu B_0}{l\,\omega_{ci}},
\label{eq:Eprimeprime}
\end{equation}
which has been applied to GAEs \cite{Belova2024}. In the present simulation,
however, the amplitude and frequency vary in time, the MHD fields contain an
$n=0$ component, $E''$ is defined for one dominant $l$, and $\mu$ is evaluated
with its first-order adiabatic definition. Therefore, we use the constant-$E'$
and constant-$E''$ lines as approximate references.

\begin{figure}[!htbp]
\centering
\includegraphics[width=\textwidth]{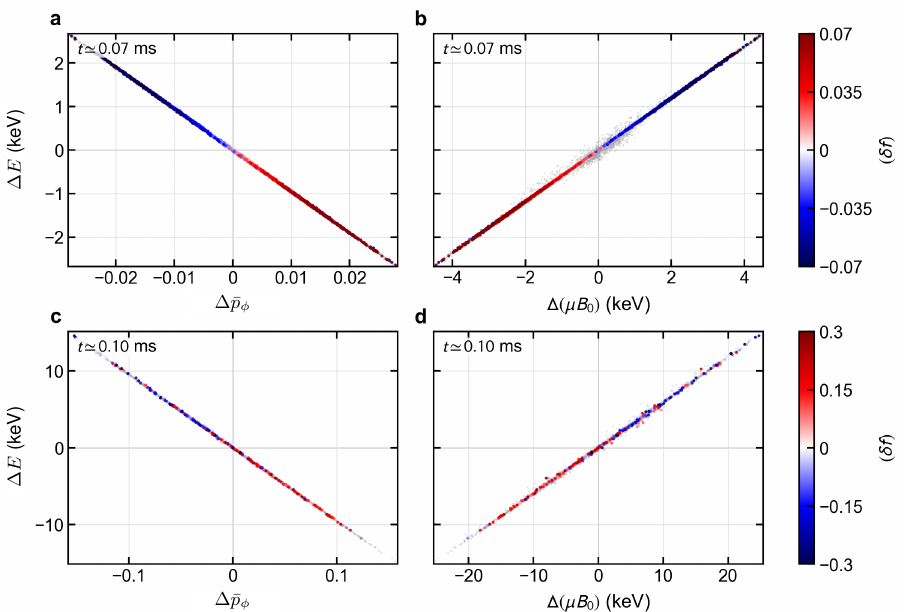}
\caption{Per-marker changes between averages over two successive
complete transit periods. Comparisons near $t\simeq0.07$~ms are shown in
(a) and (b), and those near $t\simeq0.10$~ms in (c) and (d). The
change $\Delta E$ is plotted versus $\Delta\bar p_\phi$ in (a) and (c) and
versus $\Delta(\mu B_0)$ in (b) and (d), where
$\bar p_\phi=p_\phi/(e_h\psi_{\max})$. The displacements follow
$\Delta E'=0$ in (a) and (c) and $\Delta E''=0$ in (b) and (d). The markers are
drawn from the first $2\times10^4$ tracked markers of
figure~\ref{fig:resmap}. Colored points indicate markers near the $p=4$
resonance ($|p-4|\le0.4$), and gray points show the remaining markers.}
\label{fig:invariants}
\end{figure}

The changes in $E$, $\bar p_\phi$ and $\mu B_0$ of the first $2\times10^4$
tracked markers are compared with the constant-$E'$ and constant-$E''$
relations in figure~\ref{fig:invariants}. For the markers near the $p=4$
resonance ($|p-4|\le0.4$), the fitted slopes of $\Delta E$ versus
$\Delta\bar p_\phi$ are $-95.3$ and $-95.5$~keV in the linear growth phase and
the nonlinear phase, respectively. These values are close to the predicted
slope $(\omega/n)e_h\psi_{\max}=-95.3$~keV of the constant-$E'$ line. The
corresponding slopes of $\Delta E$ versus $\Delta(\mu B_0)$ are $0.594$ and
$0.592$, which are close to the slope $\omega/(l\omega_{ci})=0.595$ of the
constant-$E''$ line. These slopes support the fundamental harmonic $l=+1$,
while an $l=0$ interaction would leave $\mu$ unchanged. The agreement with both
relations is consistent with the single-$n$, single-harmonic description. The
other markers (gray points) follow the same slopes. Therefore, this alignment
does not by itself show that an individual marker is resonant. A resonant
marker is identified by the proximity of $p$ to an integer and by relatively
large displacements along these lines.

For the markers near the $p=4$ resonance, the median and the 90th and 99.5th
percentiles of $|\Delta E|$ between the first and last complete transit
averages in the tracked interval ($0.070$--$0.105$~ms) are $2.3$, $8.0$ and
$15$~keV, respectively.

Along the constant-$E''$ direction, energy loss is accompanied by a decrease
in $\mu B_0$. From the measured slope
and
equation~\eqref{eq:dlambda}, we have
$\mathrm{d}\Lambda=(\omega_{ci}/\omega-\Lambda)\mathrm{d}E/E$. Since
$\omega_{ci}/\omega$ exceeds $\Lambda$ for the resonant markers, an ion that
loses energy also moves to smaller $\Lambda$. This relation among the changes
in $E$, $\mu B_0$ and $\Lambda$ explains the direction of the later
pitch-angle redistribution.

\begin{figure}[!htbp]
\centering
\includegraphics[width=\textwidth]{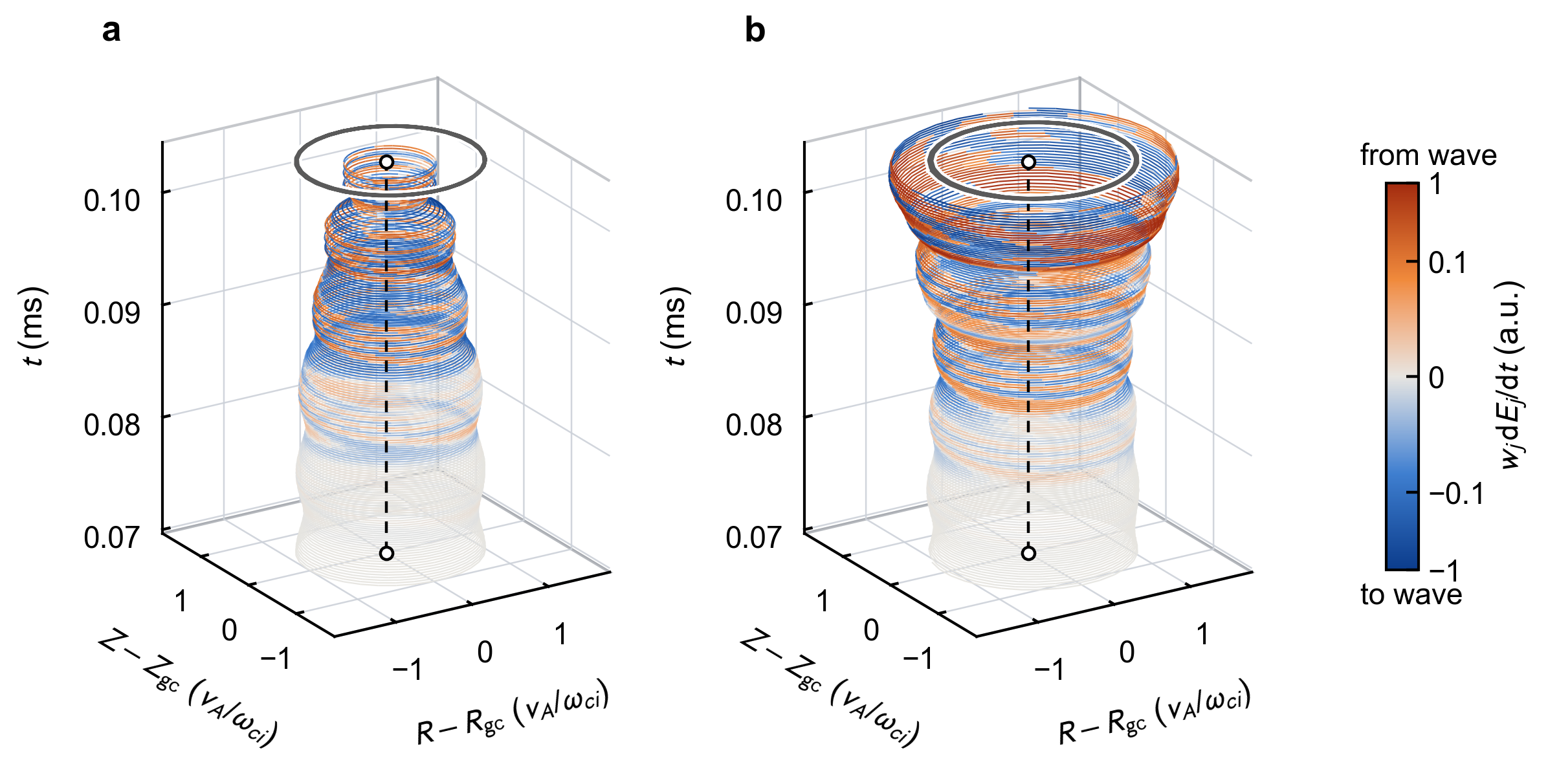}
\caption{Gyro-orbits of two markers near $p=4$ during $0.070$--$0.105$~ms for
(a) the marker losing $15.8$~keV and (b) the marker gaining $21.5$~keV. The
positions relative to the guiding center,
$(R-R_{\mathrm{gc}},Z-Z_{\mathrm{gc}})$, are normalized by $v_A/\omega_{ci}$
and stacked along the time axis in orthographic projection. Color shows the
instantaneous weighted energy-exchange rate
$w_j\,\mathrm{d}E_j/\mathrm{d}t$ on the same arcsinh scale in both panels.
Blue and orange represent
energy transfer to and from the wave, respectively. Dashed lines represent the
guiding centers. The solid ring at the top of each panel marks the initial
Larmor radius. Between the first and last gyrations, the
Larmor radius $\rho_g$ (mean distance from the guiding center over one
gyration) decreases by $51\%$ in (a) and increases by $37\%$ in (b).}
\label{fig:gyroorbit}
\end{figure}

The energy exchange and gyromotion of two markers near the $p=4$ resonance,
one losing and one gaining energy, are shown in figure~\ref{fig:gyroorbit}
during $0.070$--$0.105$~ms. For these markers, the local kinetic energies are
calculated directly from the velocity components,
\[
E_\perp=\tfrac12 m_h v_\perp^2,\qquad
E_\parallel=\tfrac12 m_h v_\parallel^2.
\]
These markers are taken from the first $4\times10^4$ tracked markers, and
their energy changes are among the largest in this set. The marker positions relative
to the guiding center $(R_{\mathrm{gc}},Z_{\mathrm{gc}})$ are normalized by
$v_A/\omega_{ci}=6.44$~cm and stacked along the time axis. Color represents
the instantaneous weighted energy-exchange rate
$w_j\,\mathrm{d}E_j/\mathrm{d}t$.

For the marker in figure~\ref{fig:gyroorbit}(a), $E$ decreases by $15.8$~keV,
with $E_\perp$ decreasing by $24.6$~keV and $E_\parallel$ increasing by
$8.8$~keV, and the Larmor radius $\rho_g$ decreases by $51\%$. For the marker
in figure~\ref{fig:gyroorbit}(b), $E$ increases by $21.5$~keV, with $E_\perp$
increasing by $35.9$~keV and $E_\parallel$ decreasing by $14.5$~keV, and
$\rho_g$ increases by $37\%$. This indicates that the energy is exchanged
through the gyromotion and that an ion that drives the wave converts its
perpendicular energy into wave and parallel energy. In each poloidal transit,
more than $80\%$ of the net energy change occurs on the inboard half of the
orbit ($R_{\mathrm{gc}}<R_{\mathrm{ax}}$), so that $\rho_g$ changes in steps.
The Larmor radius is also modulated once per poloidal transit by $7\%$ and
$4\%$ in figures~\ref{fig:gyroorbit}(a) and (b), respectively. This weaker
modulation is due to the equilibrium variation $\rho_g\propto B^{-1/2}$
between the inboard and outboard midplane crossings.

For the marker in figure~\ref{fig:gyroorbit}(a), the pitch-angle variable
$\Lambda=\mu B_0/E$ decreases from $0.55$ to $0.17$.
If $\mu$ were held fixed as in the low-frequency guiding-center formulation,
we would instead have $\mathrm{d}\Lambda=-\Lambda\,\mathrm{d}E/E>0$. The
observed decrease in $\Lambda$ indicates that the
$\mathrm{d}\mu_j/\mathrm{d}t$ term dominates $\mathrm{d}\Lambda_j/\mathrm{d}t$
and that omitting it would reverse the sign of the pitch-angle term in
equation~\eqref{eq:weight}.

\FloatBarrier
\subsection{Energetic-particle redistribution}
\label{sec:gae-redistribution}

\begin{figure}[!htbp]
\centering
\includegraphics[width=\textwidth]{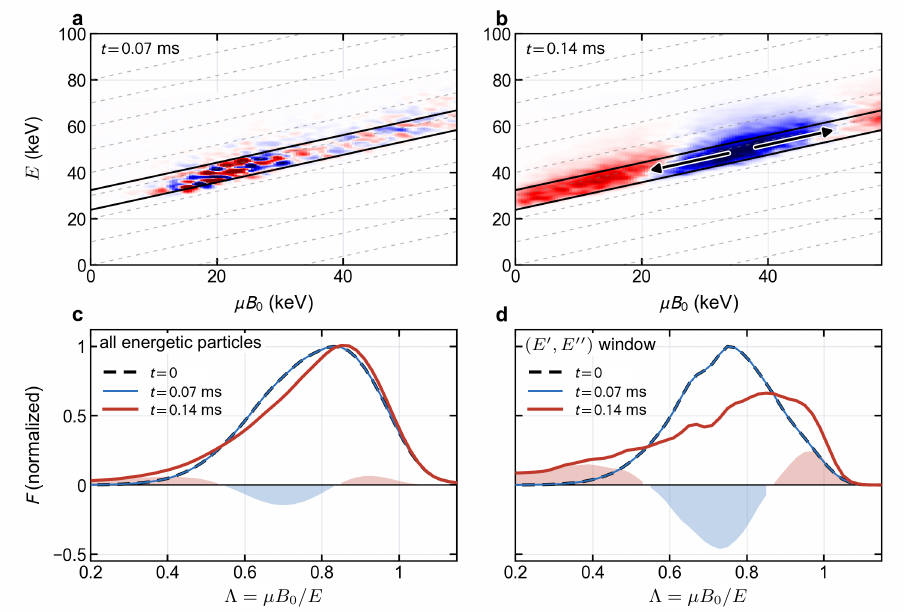}
\caption{Energetic-particle redistribution in $(\mu B_0,E)$ space.
Color represents the particle-number perturbation $\delta N$ for
$E'=186\pm8.5$~keV at (a) $t=0.07$~ms and (b) $t=0.14$~ms, with independent
color scales. Blue and red represent $\delta N<0$ and $\delta N>0$,
respectively. Thin dashed lines represent constant $E''$, and thick black
lines bound the additional range $E''=28\pm4.3$~keV used only in (d). Arrows
indicate redistribution along constant-$E''$ lines. Pitch-angle
distributions are shown for (c) all energetic particles and (d) those in the
$(E',E'')$ window defined by both ranges at each time. These curves are normalized
by the initial peak in each panel, and shading represents the change from the initial
distribution at $t=0.14$~ms.}
\label{fig:phasespace}
\end{figure}

The energetic-particle redistribution in phase space is shown in
figure~\ref{fig:phasespace} without the $|\delta f|$ selection of the tracked
markers. In figures~\ref{fig:phasespace}(a) and (b), the perturbation of the number
of particles in each phase-space cell, $\delta N=\sum_{j\in\mathrm{cell}}w_j$,
is projected onto $(\mu B_0,E)$ for $E'=186\pm8.5$~keV. The thick black
lines bound the additional range $E''=28\pm4.3$~keV used only in
figure~\ref{fig:phasespace}(d). The $(E',E'')$ window defined by both
ranges is centered on the region of largest $|\delta f|$ in the linear growth
phase and is located at lower $E''$ than the markers near the $p=4$ resonance
analyzed in section~\ref{sec:gae-resonance}. In the linear growth phase,
positive and negative $\delta N$ regions are formed within this window. At
$t=0.14$~ms after saturation, the perturbed regions are broadened and overlap
in the projection. This results in a negative $\delta N$ region near the
initial maximum and positive $\delta N$ regions on both sides along
constant-$E''$ lines. The positive $\delta N$ in figure~\ref{fig:phasespace}(b) extends to
$\mu B_0\approx0$. This indicates that some particles approach the
field-aligned limit with nearly vanishing perpendicular energy.

In figures~\ref{fig:phasespace}(c) and (d), the pitch-angle marginal
distributions $F$ of the total distribution function $F_0+\delta f$ are
shown for all energetic particles and for
those in the $(E',E'')$ window at each time, respectively. Here, $F$
represents the number of particles per unit $\Lambda$. All curves are
normalized by the peak of the corresponding initial distribution, and the
shading represents the change from that distribution at $t=0.14$~ms. The
distributions are smoothed over a pitch-angle interval of width $0.05$.

In figure~\ref{fig:phasespace}(c), the value at the initial peak near
$\Lambda=0.83$ (above $\Lambda_0$ because $F$ includes the
phase-space volume element) decreases by about $1\%$. The largest depletion
occurs near $\Lambda=0.69$ and amounts to $15\%$ of the initial peak value. In
figure~\ref{fig:phasespace}(d), the value at the initial peak at
$\Lambda=0.75$ decreases by about $45\%$, while the distribution increases on
both sides of the depleted region.

Local and global flattening along constant-$E'$ lines has been found at
low-frequency Alfv\'en-eigenmode resonances \cite{Todo2025}, and the same type
of one-dimensional redistribution along constant-$E''$ lines has been reported
for NSTX-U GAEs \cite{Belova2024}.

\begin{figure}[!htbp]
\centering
\includegraphics[width=\textwidth]{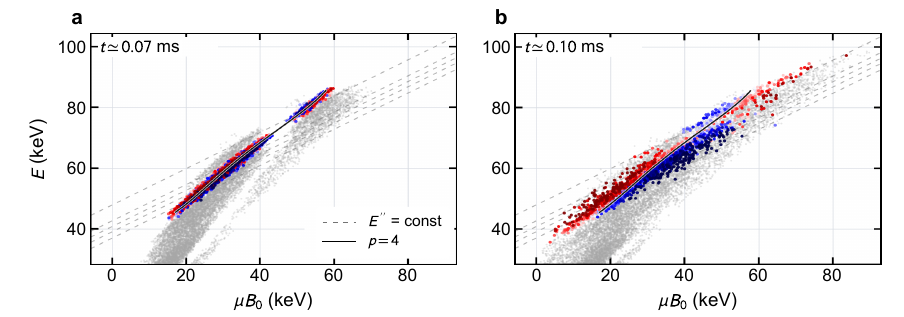}
\caption{Redistribution in $(\mu B_0,E)$ space. Color represents
$\delta f$ at (a) $t=0.07$~ms and (b) $t=0.10$~ms for the
markers with $|p-4|\le0.4$ among the first $2\times10^4$ tracked markers
ranked by $|\delta f|$ at $t=0.07$~ms, with independent color
scales. Red (blue) represents $\delta f>0$ ($\delta f<0$). Gray points
represent the other markers among these $2\times10^4$. Thin dashed lines represent constant
$E''$, and the same black curve in both panels represents the $p=4$
resonance.}
\label{fig:band}
\end{figure}

For low-frequency Alfv\'en eigenmodes, $\mu$ is conserved, so that the
distribution at fixed $\mu$ in $(p_\phi,E)$ contains the complete dynamics and
each resonance is a single curve in this plane. For the
cyclotron resonance, on the other hand, $\mu$ changes and the particles move
along the constant-$E'$ and constant-$E''$ lines in $(E,\mu,p_\phi)$ space. At
fixed $E'$, $p_\phi=n(E-E')/\omega$ is determined by $E$, so that the
$(\mu B_0,E)$ plane plays the role of the $(p_\phi,E)$ plane at fixed $\mu$.
In figures~\ref{fig:phasespace}(a) and (b), however, the markers are taken
from a finite range of $E'$, and markers with different $p_\phi$, and hence
different $p$, are superposed at each point of the $(\mu B_0,E)$ projection.
This superposition is substantial, because $\langle\Omega_{ci}\rangle$ is about
30 times $\langle\omega_\theta\rangle$ for the markers near the $p=4$
resonance, so that $p$ in equation~\eqref{eq:res} changes rapidly with
$p_\phi$. In
addition, the redistribution regions of the closely spaced neighboring resonances
broaden and overlap each other as the mode grows. Therefore, the redistribution near an individual resonance is examined with the
tracked markers in figure~\ref{fig:band}, where
the markers near the $p=4$ resonance of section~\ref{sec:gae-resonance}
($|p-4|\le0.4$) are followed. In the linear growth phase, positive and
negative $\delta f$ regions alternate near the resonance curve. In the
nonlinear phase, these regions extend along the constant-$E''$ lines and
separate onto opposite sides of the $p=4$ resonance curve, with the
arrangement reversed near the injection energy.

\begin{figure}[!htbp]
\centering
\includegraphics[width=\textwidth]{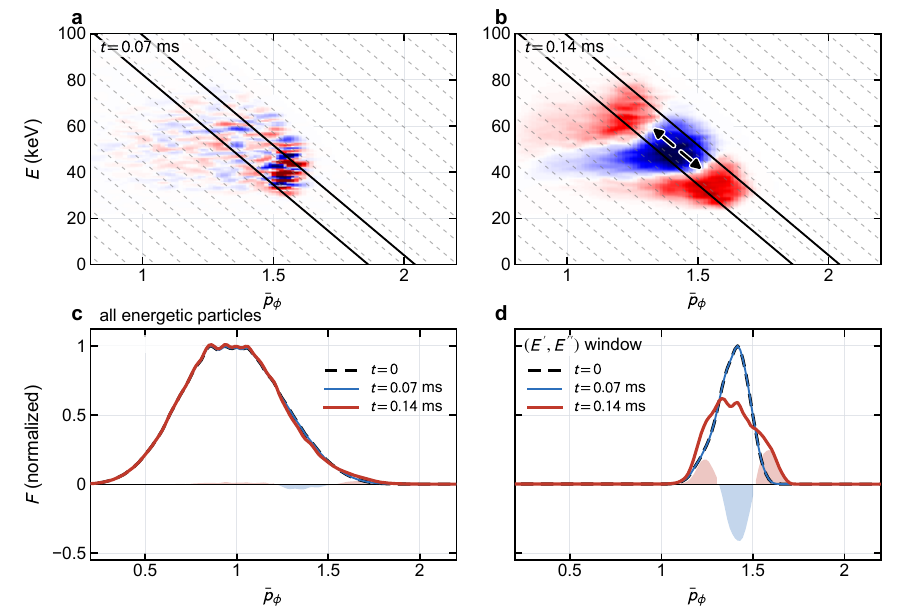}
\caption{Energetic-particle redistribution in $(\bar p_\phi,E)$ space.
Color represents the particle-number perturbation $\delta N$ within
$E''=28\pm4.3$~keV at (a) $t=0.07$~ms and (b) $t=0.14$~ms, with the same color convention as in
figure~\ref{fig:phasespace}. Thin dashed lines represent constant $E'$, and
thick lines bound the additional range $E'=186\pm8.5$~keV used only in (d).
Arrows indicate redistribution along the constant-$E'$ lines. The
distributions $F$ per unit $\bar p_\phi$ for (c) all energetic particles and
(d) those in the $(E',E'')$ window at each time are normalized by
their initial peak values. Shading represents the change from the initial
distribution at $t=0.14$~ms.}
\label{fig:phasespace_pphi}
\end{figure}

The redistribution along the constant-$E'$ lines in $(\bar p_\phi,E)$ space
is shown in figure~\ref{fig:phasespace_pphi}. In
figures~\ref{fig:phasespace_pphi}(c) and (d), the maximum absolute change in
the overall $\bar p_\phi$ distribution is less than $4\%$ of its initial peak
value, while the distribution in the $(E',E'')$ window decreases by about
$41\%$ at its initial peak. This global change is small compared with the $15\%$
depletion of the overall pitch-angle distribution in
figure~\ref{fig:phasespace}(c). This is consistent with redistribution
primarily in velocity space and weak radial transport up to $t=0.14$~ms. Such
redistribution, with only small changes in the radial profiles of resonant
particles in about $0.1$~ms, has also been reported for the dominant $n=-10$
NSTX-U GAE, for which the changes in parallel energy and $p_\phi$ have the
same sign because the mode is counter-propagating, and this reduces the
associated radial displacement \cite{Belova2024}.

\FloatBarrier

\section{Conclusions}
\label{sec:conclusion}

In this paper, we developed a full-orbit energetic-particle $\delta f$
module in MEGA, in which wave-induced magnetic-moment changes are
retained and the particle current is coupled to nonlinear one-fluid MHD\@.
In the low-field DIII-D benchmark, it was found that the most unstable sampled
mode is $n=-16$, with $\gamma/\omega_{ci}=0.0065$ and
$\omega/\omega_{ci}=0.595$. The propagation direction, toroidal mode number
and frequency of this mode are consistent with the experimental observations
and estimates. The near-axis localization and shear
polarization of this mode indicate that it is a GAE\@. The growth
rate peaks at the same $|n|$ as in HYM and increases with the
energetic-particle density in both codes \cite{Belova2022}.

Most of the tracked resonant particles are co-passing and interact with the
mode through poloidal sidebands of the $l=+1$ Doppler-shifted cyclotron
resonance. The changes in their energy, magnetic moment and toroidal
canonical momentum are consistent with the two approximate wave--particle
invariants $E'$ and $E''$. In the resolved gyro-orbits, the cyclotron
interaction redistributes energy between perpendicular and parallel motion.
In the examined driving orbit, perpendicular energy is converted into wave
energy and parallel energy, and the Larmor radius decreases. The orbit
absorbing wave energy shows the opposite changes. This confirms that the
wave-induced magnetic-moment change must be retained for the correct sign
of the pitch-angle contribution to the weight evolution
and for the associated pitch-angle redistribution.

After saturation, the pitch-angle distribution is locally flattened. Within
the selected $(E',E'')$ window, the value at the initial pitch-angle peak
decreases by about $45\%$. For all energetic particles, the largest depletion
of the pitch-angle distribution is $15\%$ of its initial peak, while the
maximum absolute change in the canonical-momentum distribution is less than
$4\%$ of its initial peak value. These results are consistent with
redistribution primarily in velocity space and weak radial transport up to
$t=0.14$~ms. Similar results have been reported in nonlinear simulations of
an NSTX-U GAE \cite{Belova2024}.

The one-fluid MHD model of the bulk plasma does not include two-fluid wave
dispersion, thermal-ion finite-Larmor-radius effects and thermal-ion
resonances, which can be important for sub-cyclotron-frequency modes
\cite{Lestz2020,Belova2017,Dendy1992}. These effects are included
self-consistently in a hybrid particle-in-cell model in which full-orbit
thermal ions and energetic particles are coupled to a massless electron fluid.
In such a model, the finite-Larmor-radius effects and the thermal-ion
resonances arise from the full-orbit ion motion, and the two-fluid dispersion
arises from the Hall term in the generalized Ohm's law of the electron fluid.
In future work, we plan to use this hybrid particle-in-cell model to clarify
how these processes affect the dynamics of high-frequency Alfv\'en eigenmodes
and the associated redistribution of energetic particles and thermal ions.

% --- back matter ------------------------------------------------------------
\ack{The authors thank Dr. Shizhao Wei and Dr. Jialei Wang for
valuable discussions. The numerical simulations were performed on ``Plasma
Simulator'' of the National Institute for Fusion Science (NIFS) with the support
and under the auspices of the NIFS Collaboration Research program
(NIFS26KISC029). The authors declare no conflicts of interest.}

\funding{This work was supported by the NIFS Collaboration Research Program and
by the JSPS KAKENHI (Grant Number JP24H00207).}

\data{The data that support the findings of this study are available from the
corresponding author upon reasonable request.}

\end{document}